\documentclass[aps,pra,reprint,superscriptaddress,amsmath,amssymb,floatfix]{revtex4-2}
\usepackage[T1]{fontenc}
\usepackage{dcolumn}
\usepackage{bm}
\usepackage[colorlinks=true,allcolors=blue]{hyperref}

\allowdisplaybreaks
\newcolumntype{d}[1]{D{.}{.}{#1}}
\newcommand*{\cent}[1]{\multicolumn{1}{c}{$#1$}}
\newcommand*{\sot}{(\rho^i\rho^j)^{(2)}}
\newcommand*{\rot}{(\rho^i\rho^j\rho^k)^{(3)}}

\begin{document}

\title{Nonrelativistic wave function of the hydrogen molecular ion}

\author{Mateusz Pa\'ntak}
\affiliation{Faculty of Physics, University of Warsaw, Pasteura 5, 02-093 Warsaw, Poland}

\author{Vojt\v{e}ch Patk\'o\v{s}}
\affiliation{Faculty of Mathematics and Physics, Charles University, Ke Karlovu 3, 121 16 Prague 2, Czech Republic}

\author{Krzysztof Pachucki}
\affiliation{Faculty of Physics, University of Warsaw, Pasteura 5, 02-093 Warsaw, Poland}

\date{\today}

\begin{abstract}
We construct a nonadiabatic basis for the hydrogen molecular ion with a novel angular momentum representation.
This representation allows matrix elements to be generated automatically using computer algebra programs.
With a moderate number of basis functions, we obtain highly accurate nonrelativistic energies and electron--proton
contact densities for 24 rovibrational states of H$_2^+$ with $v=0-5$ and $L=0-3$.
\end{abstract}
\maketitle

\section{Introduction}

Precision spectroscopy of hydrogen molecular ions provides tests of
quantum electrodynamics (QED) and determinations of electron--nucleus mass ratios~\cite{karr:23}.
Their transition frequencies can be measured accurately~\cite{Alighanbari2020,Patra2020,Kortunov2021,Schenkel2024,Alighanbari2025}
and calculated using the nonrelativistic QED approach.
In this approach, energy levels are expanded in powers
of the fine-structure constant $\alpha$.
The relativistic $\alpha^4\,m_e$, leading radiative $\alpha^5\,m_e$, and higher-order relativistic $\alpha^6\,m_e$ corrections are evaluated in perturbation
theory with a nonrelativistic wave function that includes the coupled
electronic and nuclear motion~\cite{Korobov2008,Korobov2014,Karr2020,KorobovKarr2021,Zhong2026},
while the higher-order $\alpha^7\,m_e$ corrections are obtained within the Born--Oppenheimer approximation.

Early nonadiabatic variational calculations were performed by Bishop and
Cheung~\cite{Bishop1977}. An effective vibration--rotation Hamiltonian
for diatomic molecules was developed by Bunker and
Moss~\cite{BunkerMoss1977}, and nonadiabatic calculations for H$_2^+$
and its isotopologues were reported by Moss~\cite{Moss1999}.
Direct variational calculations including the coupling between
$\Sigma$ and $\Pi$ components were carried out by Taylor
\textit{et al.}~\cite{Taylor1999}.

Highly accurate ground-state energies of H$_2^+$ have been obtained with
exponential and Hylleraas expansions. Korobov~\cite{Korobov2000}
combined correlated exponentials with multiple-precision arithmetic
to obtain 18 significant digits.
High-precision variational energies were also reported in
Refs.~\cite{BaileyFrolov2002,Yan2003,CassarDrake2004}.
Karr and Hilico~\cite{KarrHilico2006} obtained extensive sets of rovibrational
energies and studied their dependence on the mass ratios.
Using multiple Hylleraas basis sets,
Li \textit{et al.}~\cite{Li2007} and Ning and Yan~\cite{NingYan2014}
reached about 30 and 34 significant digits, respectively.
The free complement method was applied to the ground and excited states
by Hijikata \textit{et al.}~\cite{Hijikata2009} and Nakashima
\textit{et al.}~\cite{Nakashima2013}.
The exponential method has recently been implemented
at arbitrary working precision in the SWEXPHC package of Korobov
and Bu\v{s}a~\cite{KorobovBusa2026}.

Here we adapt the angular decomposition of the nonrelativistic wave function, originally introduced
for the hydrogen molecule~\cite{PachuckiKomasa2018}, to the three-body molecular ion.
For an arbitrary total orbital angular momentum $L$, the wave function is
expanded in $\Sigma$, $\Pi$, $\Delta$, $\Phi$, and higher components~\cite{KolosWolniewicz1963}.
Each angular momentum component has an independent polynomial-exponential expansion.
The formulas for the matrix elements between all angular momentum components
are obtained by symbolic differentiation and reduced to analytic three-body integrals.

As an example, we consider H$_2^+$ and calculate energies and electron--proton contact
densities for $v=0,\ldots,5$ and $L=0,\ldots,3$. We include the $\Sigma$, $\Pi$,
$\Delta$, and $\Phi$ components, which give the complete angular expansion
for these states with $L\leq3$. For moderate $L>3$, the contribution of the first omitted
component to the energy is estimated to be of order $10^{-24}$ atomic units (a.u.)
(see Sec.~\ref{sec:numerics}).
Our aim is to use the same angular representation in accurate
nonadiabatic calculations of the relativistic and QED corrections
to the hyperfine structure of H$_2^+$ and HD$^+$~\cite{Korobov2020hfs,Karr2020,Haidar2022}.

\section{Wave function}
The nonrelativistic Hamiltonian of the hydrogen molecular ion is
\begin{align}
H = \frac{\vec P_A^{\,2}}{2\,M_A} + \frac{\vec P_B^{\,2}}{2\,M_B} + \frac{\vec p_e^{\,2}}{2\,m_e} -\frac{1}{r_A} -\frac{1}{r_B} + \frac{1}{R}\,,\label{eq:13}
\end{align}
where $M_A$, $M_B$, and $m_e$ are the masses of the nuclei and of the electron.
Atomic units are used throughout.
The interparticle distances are $r_A=|\vec r_A|$, $r_B=|\vec r_B|$, and $R=|\vec R|$, with
\begin{align}
\vec r_A =&\ \vec r_e-\vec R_A\,,\label{eq:1}\\
\vec r_B =&\ \vec r_e-\vec R_B\,,\label{eq:2}\\
\vec R =&\  \vec R_A-\vec R_B  = \vec r_B-\vec r_A\,,\label{eq:3}
\end{align}
where $\vec R_A$, $\vec R_B$, and $\vec r_e$ denote the laboratory-frame positions of nuclei $A$ and $B$ and of the electron, respectively.
We define
\begin{align}
\rho^i=&\ \delta_\perp^{ij}\, r_A^j =  \delta_\perp^{ij}\, r_B^j\,,\label{eq:4} \\
\delta_\perp^{ij} =&\ \delta^{ij}-n^i\,n^j\,,\label{eq:5} \\
n^i =&\ \frac{R^i}{R}\,,\label{eq:6}
\end{align}
and construct the following symmetric and traceless tensors,
\begin{align}
\sot \equiv&\ \rho^i\rho^j-\frac{\delta_\perp^{ij}}{2}\,\rho^{2}\,,\label{eq:7}\\
\rot \equiv&\ \rho^i\rho^j\rho^k -\frac{\rho^2}{4}\,(\delta_\perp^{ij}\,\rho^k + \delta_\perp^{jk}\,\rho^i +\delta_\perp^{ki}\,\rho^j)\,,\label{eq:8}
\end{align}
such that
\begin{align}
\rho^i\,\rho^i =&\ \rho^2\,,\label{eq:9}\\
\sot\,\sot =&\ \frac{\rho^4}{2}\,,\label{eq:10} \\
\rot\,\rot =&\ \frac{\rho^6}{4}\,,\label{eq:11}
\end{align}
where
\begin{align}
 \rho^2 =&\ \frac{1}{4\,R^2}\,(R+r_A+r_B)(-R+r_A+r_B)
 \nonumber \\ &\times  (R+r_A-r_B)(R-r_A+r_B)\,.\label{eq:12}
\end{align}
For states of natural parity $(-1)^L$, the internal wave function for an arbitrary
total orbital angular momentum $L$ and its projection $M$ is constructed as follows,
\begin{align}
\Psi^{L,M}(\vec r_A, \vec r_B)&=\Psi^{L,M}_\Sigma+\Psi^{L,M}_\Pi+\Psi^{L,M}_\Delta+\Psi^{L,M}_\Phi+\ldots\,,\label{eq:14}
\end{align}
where only components with $\Lambda\leq L$ are included and
\begin{align}
\Psi^{L,M}_\Sigma&={\cal Y}_{L,M}\,\Phi^L_\Sigma\,,\label{eq:15}\\
\Psi^{L,M}_\Pi&=\sqrt{\frac{2}{L(L+1)}}\,\rho^i\left(\nabla^i{\cal Y}_{L,M}\right)\Phi^L_\Pi\,,\label{eq:16}\\
\Psi^{L,M}_\Delta&=\sqrt{\frac{4}{(L-1)L(L+1)(L+2)}}\nonumber \\ &\times
\sot\,\left(\nabla^i\nabla^j{\cal Y}_{L,M}\right)\,\Phi^L_\Delta\,,\label{eq:17}\\
\Psi^{L,M}_\Phi&=\sqrt{\frac{8}{(L-2)(L-1)L(L+1)(L+2)(L+3)}}\nonumber \\ &\times
\rot\,\left(\nabla^i\nabla^j\nabla^k{\cal Y}_{L,M}\right)\,\Phi^L_\Phi\,.\label{eq:18}
\end{align}
Here, $\vec \nabla \equiv \vec\nabla_R$ and
\begin{align}
 {\cal Y}_{L,M} \equiv {\cal Y}_{L,M}(\vec R) =&\ \sqrt{4\,\pi}\,R^L\,Y_{L,M}(\hat R)\label{eq:19}
\end{align}
is a solid harmonic.

\section{Matrix elements}
All matrix elements are obtained using the summation formula for spherical harmonics,
 \begin{equation}
 \begin{aligned}
 &\frac{1}{2\,L+1}\sum_M {\cal Y}^*_{L,M}(\vec R')\,{\cal Y}_{L,M}(\vec R)\\
 &\quad= R'^L\,R^L\,P_L(\vec n'\cdot\vec n)\,,
 \end{aligned}
 \label{eq:20}
 \end{equation}
and the following expansion of the Legendre polynomial,
 \begin{align}
 P_L(x) = \sum_{k=0}^L\,\binom{L}{k}\,\binom{L+k}{k}\,\biggl(\frac{x-1}{2}\biggr)^k\,.\label{eq:21}
\end{align}
We start with the matrix elements of a rotationally invariant operator $Q$ that
commutes with $\vec R$, $[Q,\vec R]=0$. In this case,
\begin{align}
\langle\Psi_\Sigma^{L,M}|Q|\Psi_\Sigma^{L,M}\rangle =&\  \langle\Phi_\Sigma^L | Q\,R^{2L} |\Phi_\Sigma^L\rangle\,,\label{eq:22}
\\
\langle\Psi_\Pi^{L,M}|Q|\Psi_\Pi^{L,M}\rangle =&\ \langle\Phi_\Pi^L |\rho^i\,Q\,\rho^i\,R^{2L-2} |\Phi_\Pi^L\rangle\,,\label{eq:23}
\\
\langle\Psi_\Delta^{L,M}|Q|\Psi_\Delta^{L,M}\rangle =&\ \langle\Phi_\Delta^L | \sot\,Q\,\sot
\nonumber \\ &\times R^{2L-4}\,|\Phi_\Delta^L\rangle\,,\label{eq:24}
\\
\langle\Psi_\Phi^{L,M}|Q|\Psi_\Phi^{L,M}\rangle =&\ \langle\Phi_\Phi^L | \rot\,Q\,\rot
\nonumber \\ &\times R^{2L-6}\,|\Phi_\Phi^L\rangle\,,\label{eq:25}
\end{align}
and all the off-diagonal matrix elements vanish.
For $Q=1$ and for the Coulomb potential $Q=V=-1/r_A-1/r_B+1/R$, they are simplified further using Eqs.~\eqref{eq:9}--\eqref{eq:11}.
Another case is the electron kinetic energy $Q=\vec p_e^{\,2}=-\vec\nabla_e^{\,2}$,
which also commutes with $\vec R$. Its matrix elements are simplified using
\begin{align}
 \nabla_e^j\rho^i=\delta_\perp^{ij}\,,\label{eq:26}
\end{align}
and
\begin{align}
 \vec\nabla_e\Phi_\Lambda
 =\frac{\vec r_A}{r_A}\,\frac{\partial\Phi_\Lambda}{\partial r_A}
 +\frac{\vec r_B}{r_B}\,\frac{\partial\Phi_\Lambda}{\partial r_B}\,.\label{eq:27}
\end{align}
For the angular reduction of the nuclear kinetic energy, we use the operator identity
\begin{align}
 \langle\Phi | X\, \vec\nabla_A^2\,X |\Phi\rangle =&\
\langle \Phi | \vec \nabla_A\,X^2\,\vec\nabla_A |\Phi\rangle +\langle\Phi | X\, (\vec\nabla_A^2\,X) |\Phi\rangle\,,\label{eq:28}
\end{align}
where $X$ is a real function of all coordinates; real solid harmonics may be used in the angular reduction.
For orthogonal angular factors, such that $\sum_M X'X=0$, the corresponding off-diagonal matrix elements, after averaging over $M$, are
\begin{align}
 \langle\Phi' | X'\, \vec\nabla_A^2\,X |\Phi\rangle =&\
 2\,\langle\Phi' | X'\, (\vec\nabla_A X)\,\vec\nabla_A |\Phi\rangle
 \nonumber \\ &\
 +  \langle\Phi' | X'\, (\vec\nabla_A^2\,X) |\Phi\rangle\,.\label{eq:29}
 \end{align}
Since $\vec \nabla^2 {\cal Y}_{L,M}=0$ and
\begin{align}
[\nabla_A^j\,,\,\rho^i] =&\
-r_B^k\, \bigg(\delta^{jk}_\perp\,\frac{R^i}{R^2} +\delta^{ji}_\perp\,\frac{R^k}{R^2}\bigg)\,,\label{eq:30}
\end{align}
the matrix elements of the nuclear kinetic energy operator take the following form:
\begin{widetext}
\begin{align}
\langle\Psi_\Sigma^{L,M}|\vec\nabla_A^2|\Psi_\Sigma^{L,M}\rangle =&\  \langle\Phi_\Sigma^L | \vec\nabla_A\,R^{2\,L}\,\vec\nabla_A | \Phi_\Sigma^L\rangle\,,\label{eq:31}
\\[1ex]
\langle\Psi_\Pi^{L,M}|\vec\nabla_A^2|\Psi_\Pi^{L,M}\rangle =&\
\langle\Phi_\Pi^L | \vec\nabla_A\,\rho^2\,R^{2\,L-2}\,\vec\nabla_A - 2\,L\,\rho^2\,R^{2\,L-4} | \Phi_\Pi^L\rangle\,,\label{eq:32}
\\[1ex]
\langle\Psi_\Delta^{L,M}|\vec\nabla_A^2|\Psi_\Delta^{L,M}\rangle =&\
\langle\Phi_\Delta^L | \vec\nabla_A\,\rho^4/2\,R^{2L-4}\,\vec\nabla_A - 4\,(L-1)\,\rho^4/2\,R^{2L-6}\,| \Phi_\Delta^L\rangle\,,\label{eq:33}
\\[1ex]
\langle\Psi_\Phi^{L,M}|\vec\nabla_A^2|\Psi_\Phi^{L,M}\rangle =&\
\langle\Phi_\Phi^L | \vec\nabla_A\,\rho^6/4\,R^{2L-6}\,\vec\nabla_A - 6\,(L-2)\,\rho^6/4\,R^{2L-8}\, | \Phi_\Phi^L\rangle\,,\label{eq:34}
\end{align}
and
\begin{align}
\langle\Psi_\Pi^{L,M}|\vec\nabla_A^2|\Psi_\Sigma^{L,M}\rangle =&\ \sqrt{2\,L\,(L+1)}\,\langle\Phi_\Pi^L |R^{2\,L-2}\, \vec\rho\cdot\vec\nabla_A | \Phi_\Sigma^L\rangle\,,\label{eq:35}
\\[1ex]
\langle\Psi_\Delta^{L,M}|\vec\nabla_A^2|\Psi_\Pi^{L,M}\rangle =&\
\sqrt{2\,(L-1)\,(L+2)}\,\langle\Phi_\Delta^L |R^{2\,L-4}\, \rho^{2}\!/2\,\vec\rho\cdot\vec\nabla_A | \Phi_\Pi^L\rangle\,,\label{eq:36}
\\[1ex]
\langle\Psi_\Phi^{L,M}|\vec\nabla_A^2|\Psi_\Delta^{L,M}\rangle =&\
\sqrt{2\,(L-2)\,(L+3)} \,\langle\Phi_\Phi^L |R^{2\,L-6}\, \rho^{4}/4\,\vec\rho\cdot\vec\nabla_A | \Phi_\Delta^L\rangle\,,\label{eq:37}
\end{align}
together with their Hermitian conjugates; all other matrix elements vanish.
The matrix elements of $\vec\nabla_B^2$ have the same form with $\vec\nabla_A\rightarrow\vec\nabla_B$,
except for the opposite sign of the off-diagonal ones in Eqs.~\eqref{eq:35}--\eqref{eq:37}.
All these matrix elements with $\Phi=\Phi_\Sigma, \Phi_\Pi, \Phi_\Delta, \Phi_\Phi$
are calculated in a Hylleraas-type basis,
 \begin{align}
 \Phi = \Phi(r_A, r_B,R) = r_A^i\,r_B^j\,R^k\,e^{-\alpha\, r_A - \beta\, r_B - \gamma\, R}\,,\label{eq:38}
 \end{align}
and expressed in terms of a single family of integrals,
\begin{align}
 \Gamma(i,j,k) =&\ \int\frac{d^3 r_A}{4\pi}\int\frac{d^3 r_B}{4\pi}\,
 \frac{e^{-\alpha r_A-\beta r_B-\gamma R}}
 {r_A^{1-i}r_B^{1-j}R^{1-k}}
 \nonumber\\
 =&\ \bigg(-\frac{\partial}{\partial\alpha}\bigg)^i
 \bigg(-\frac{\partial}{\partial\beta}\bigg)^j
 \bigg(-\frac{\partial}{\partial\gamma}\bigg)^k
 \frac{1}{(\alpha+\beta)(\beta+\gamma)(\gamma+\alpha)}\,.\label{eq:39}
\end{align}
The derivative representation in Eq.~\eqref{eq:39} is valid for nonnegative integer indices $i$, $j$, and $k$.
As an example, the $\Sigma$ and $\Pi$ overlap matrix elements are
\begin{align}
 \langle\Phi'_\Sigma|R^{2L}|\Phi_\Sigma\rangle ={}& \Gamma(1+l,1+m,1+2L+n)\,,\label{eq:40}
 \\
 \langle\Phi'_\Pi|\rho^2R^{2L-2}|\Phi_\Pi\rangle ={}&
 \frac14\bigl[-\Gamma(1+l,1+m,1+2L+n) +2\,\Gamma(1+l,3+m,-1+2L+n)
 \nonumber\\
 &\quad -\Gamma(1+l,5+m,-3+2L+n) +2\,\Gamma(3+l,1+m,-1+2L+n)
 \nonumber\\
 &\quad +2\,\Gamma(3+l,3+m,-3+2L+n) -\Gamma(5+l,1+m,-3+2L+n)\bigr]\,,\label{eq:41}
\end{align}
\end{widetext}
where $l=i'+i$, $m=j'+j$, $n=k'+k$, and $\Gamma$ is evaluated with the nonlinear parameters
$\alpha'+\alpha$, $\beta'+\beta$, and $\gamma'+\gamma$.
Negative indices of $\Gamma$, which would arise from inverse powers of $R$, are avoided
by imposing a minimal power $k^{\min}_{\Lambda b}$ of $R$ in Eq.~\eqref{eq:42}.

\section{Numerical calculation}\label{sec:numerics}

We consider rovibrational levels of the ground $1s\sigma_g$ electronic state
with spatial parity $(-1)^L$. The expansion in Eq.~\eqref{eq:14}
contains the components $\Lambda=0,\ldots,\min(3,L)$, denoted by
$\Sigma$, $\Pi$, $\Delta$, and $\Phi$. For $L\leq 3$, these are all
the angular components. The nuclear kinetic energy couples neighboring
components. Going from $\Sigma$ to component $\Lambda$ and back
requires $2\Lambda$ couplings. For moderate $L$, this gives the
perturbative estimate
$\Delta E_\Lambda \sim (m_e/m_p)^{2\Lambda}\sim 10^{-6\Lambda}$~a.u.
For $L>3$, the first omitted component is $\Lambda=4$, with an
estimated contribution of order $10^{-24}$~a.u.; this is an order-of-magnitude estimate, not an error bound.

Each scalar function $\Phi_\Lambda^L$ is expanded in several sets
of Hylleraas functions,
\begin{align}
 \Phi_\Lambda^L
 ={}& \sum_{b=1}^{N_\Lambda}
 \sum_{\substack{i,j\geq0\\ i+j\leq \Omega_{\Lambda b}}}
 \sum_{k=k^{\min}_{\Lambda b}}^{k^{\max}_{\Lambda b}}
 c^{L}_{\Lambda b,ijk}\,
 \frac{1+(-1)^\Lambda P_{AB}}{2}
 \nonumber\\
 &\quad\times r_A^i r_B^j R^k
 e^{-\alpha_{\Lambda b}r_A-\beta_{\Lambda b}r_B-\gamma_{\Lambda b}R}\,,
 \label{eq:42}
\end{align}
where $P_{AB}$ interchanges the nuclei and $\Omega_{\Lambda b}$ is the maximum
value of $i+j$ in set $b$ of component $\Lambda$. We choose the number of sets $N_\Lambda$,
the nonlinear parameters, and the polynomial ranges separately for each
component. We optimized the $\Sigma$ basis at $L=0$ and kept it fixed
while optimizing the $\Pi$ basis at $L=1$. We proceeded in the same
way for $\Delta$ at $L=2$ and $\Phi$ at $L=3$. For each $L$, we used
these bases and extensions adapted to the individual vibrational levels.

\begin{table*}[t]
 \caption{Nonrelativistic energies $E$ and electron--proton contact
 densities $\langle\pi\delta^{(3)}(\vec r_A)\rangle$ of H$_2^+$, in a.u., for the mass ratio in
 Eq.~\eqref{eq:43}. $N$ is the number of basis functions summed over
 the angular components. The energy and contact density in each row are
 obtained from the same wave function.}
 \label{tab:states}
 \begin{ruledtabular}
 \begin{tabular}{ccr@{\quad} d{2.38} d{1.20}}
 $v$ & $L$ & $N$ & \cent{E} & \cent{\langle\pi\delta^{(3)}(\vec r_A)\rangle} \\
 0 & 0 & 16257 & -0.59713906308065691146416533850875043328 & 0.64948179514039602941 \\
 0 & 1 & 24619 & -0.59687373878609374021505337817539777 & 0.64871161444374853607 \\
 0 & 2 & 31343 & -0.5963452054910021506622650002 & 0.64718235835046897373 \\
 0 & 3 & 32729 & -0.595557638982260893015398371 & 0.64491580678560271604 \\
 \noalign{\smallskip}
 1 & 0 & 23450 & -0.58715567909953860421569842435104936075 & 0.63243610532323552680 \\
 1 & 1 & 31306 & -0.58690432092264744691902549891886246 & 0.63171513611044871275 \\
 1 & 2 & 31343 & -0.5864036315323614825632956134 & 0.63028374946040562537 \\
 1 & 3 & 32729 & -0.585657611881640618595468160 & 0.62816263386752663894 \\
 \noalign{\smallskip}
 2 & 0 & 23450 & -0.57775190442026685652598603597700305158 & 0.61667763653043791451 \\
 2 & 1 & 31327 & -0.5775140340627278906129123681147230 & 0.61600330542094465694 \\
 2 & 2 & 31658 & -0.577040237168499282850864406 & 0.61466467516290131400 \\
 2 & 3 & 32900 & -0.576334350225389224125635531 & 0.61268141009065428366 \\
 \noalign{\smallskip}
 3 & 0 & 23450 & -0.56890849873764265727409081385008648373 & 0.60212549334482819751 \\
 3 & 1 & 31328 & -0.5686837082670568826977931924351016 & 0.60149555516454256071 \\
 3 & 2 & 31749 & -0.568235992978624802766919453 & 0.60024522210210144382 \\
 3 & 3 & 32919 & -0.567569034840813830594329564 & 0.59839319650164711858 \\
 \noalign{\smallskip}
 4 & 0 & 23450 & -0.56060922085780810053830985742849751216 & 0.58870884884069539172 \\
 4 & 1 & 31341 & -0.560397171408511514135277536710462 & 0.58812136304093528283 \\
 4 & 2 & 37058 & -0.559974864828440257686258824 & 0.58695547509363850164 \\
 4 & 3 & 37358 & -0.559345838236899262006004457 & 0.58522898327918957464 \\
 \noalign{\smallskip}
 5 & 0 & 23450 & -0.55284074990583435580248506942185804348 & 0.57636598775519693583 \\
 5 & 1 & 31448 & -0.55264117155951782555763058731817 & 0.57581930034048323529 \\
 5 & 2 & 37058 & -0.552243738627676827919851129 & 0.57473457682540326576 \\
 5 & 3 & 38349 & -0.551651852943991463274569595 & 0.57312876597430313249 \\
 \end{tabular}
 \end{ruledtabular}
\end{table*}

The Hamiltonian and overlap matrix elements are obtained from the
integrals in Eq.~\eqref{eq:39}. We solve the generalized eigenvalue problem
\begin{equation}
(H - E\,S)\,\bm{c} = \bm{0}
\end{equation}
by shifted inverse iteration. With $\widetilde E \approx E-10^{-6}$,
we iterate
\begin{equation*}
\bm{c}_{n+1}\propto  (H-\widetilde E S)^{-1}\,S\,\bm{c}_n
\end{equation*}
until convergence is achieved.
The calculations use MPFUN2020~\cite{BaileyMPFUN2020} with 200 or 240
decimal digits. Numerical stability is checked by comparing results
for a fixed basis at different working precisions and by evaluating the
residual $\|H\bm{c}-ES\bm{c}\|$. Basis-set convergence is assessed by increasing the
number of basis functions.
For the largest bases, we additionally reevaluate the energies and contact densities
at 280 digits using the eigenvectors obtained at 240 digits.

Table~\ref{tab:states} gives the energies and electron--proton contact
densities for $v=0,\ldots,5$ and $L=0,\ldots,3$ at the CODATA 2022
electron--proton mass ratio~\cite{CODATA2022},
\begin{equation}
 \frac{m_e}{m_p}=0.0005446170214889 ,
 \label{eq:43}
\end{equation}
which is used exactly as written.
With the integration measure in Eq.~\eqref{eq:39}, we normalize the
full wave function as
\begin{equation*}
 \int\frac{d^3r_A}{4\pi}\int\frac{d^3r_B}{4\pi}
 \bigl|\Psi^{L,M}(\vec r_A,\vec r_B)\bigr|^2=1 .
\end{equation*}
At $r_A=0$, one has $r_B=R$ and $\vec\rho=0$, so only the $\Sigma$
component contributes directly to the contact density. With this
normalization, the contact density is
\begin{equation*}
 \langle\pi\delta^{(3)}(\vec r_A)\rangle
 =\frac14\int_0^\infty dR\,R^{2L+2}\bigl|\Phi_\Sigma^L(0,R,R)\bigr|^2 .
\end{equation*}
We evaluate this integral analytically.
Owing to the exchange symmetry of H$_2^+$,
\begin{equation}
 \langle\pi\delta^{(3)}(\vec r_A)\rangle
 =\langle\pi\delta^{(3)}(\vec r_B)\rangle .
 \label{eq:44}
\end{equation}
The number of digits given for each energy reflects the observed basis
convergence at the specified mass ratio. The contact densities are quoted to 20 decimal places.

For comparison with earlier calculations, we use the quoted decimal
values of $m_p/m_e$ as exact inputs and evaluate their reciprocals at
the working precision. For the CODATA 1986 mass ratio~\cite{CODATA1986},
\begin{equation*}
 \frac{m_p}{m_e}=1836.152701 ,
\end{equation*}
our ground-state energy for $N=12\,583$ is lower than the $N=40\,000$
result of Korobov and Bu\v{s}a~\cite{KorobovBusa2026} by
$1.43\times10^{-37}$~a.u. and lower than the $N=19\,286$ result of Hijikata
\textit{et al.}~\cite{Hijikata2009} by $2.16\times10^{-31}$~a.u.
Our energies for $(v,L)=(1,0)$ and $(0,1)$, obtained with $N=8\,213$
and $11\,882$, are lower than the finite-basis variational values of Ning and
Yan~\cite{NingYan2014} for $N=3\,322$ and $5\,706$
(Tables~III and~IV of Ref.~\cite{NingYan2014}) by $1.16\times10^{-31}$ and
$1.00\times10^{-29}$~a.u., respectively.

We also use the older mass ratios
\begin{align*}
 \frac{m_p}{m_e}&=1836.15267261 \quad\text{(CODATA 2002)},\\
 \frac{m_p}{m_e}&=1836.15267247 \quad\text{(CODATA 2006)},
\end{align*}
from Refs.~\cite{CODATA2002,CODATA2006} for comparison with other previous results.
At the CODATA 2002 ratio, our $(0,2)$ energy with $N=10\,122$
agrees with that of Karr and Hilico~\cite{KarrHilico2006} to all digits quoted by them.
At the CODATA 2006 ratio, our $(0,0)$ and $(1,0)$ energies with
$N=12\,583$ and $8\,213$ are lower than those of Hijikata
\textit{et al.}~\cite{Hijikata2009} with $N=16\,728$ by
$2.28\times10^{-30}$ and $1.60\times10^{-26}$~a.u., respectively.
For the same states, our energies are lower than the $N=22\,689$
results of Nakashima \textit{et al.}~\cite{Nakashima2013} by
$2.99\times10^{-24}$ and $1.75\times10^{-23}$~a.u., respectively.
For $(0,3)$, our energy with $N=10\,252$ is lower than the
$N=5\,118$ result of Nakashima \textit{et al.} by $8.67\times10^{-13}$~a.u.

Tang \textit{et al.}~\cite{Tang2014} specify the CODATA 2006 mass
ratio in their Eq.~(1). We calculated the $v=0$ states at both the
2002 and 2006 ratios with $N=12\,583$, $11\,882$, $10\,122$, and
$10\,252$ for $L=0,1,2,3$, respectively. For $L=0,1,3$, the energies
in their Table~I are reproduced within the quoted numerical uncertainties
at the CODATA 2002 ratio; at the CODATA 2006 ratio, they differ by
$2.17\times10^{-13}$, $2.37\times10^{-13}$, and
$3.35\times10^{-13}$~a.u., respectively. For $L=2$, the situation
is reversed: the absolute differences are
$2.77\times10^{-13}$~a.u. at the 2002 ratio and
$8.06\times10^{-17}$~a.u. at the 2006 ratio.
For $L=3$, the result at the 2002 ratio also agrees to the quoted
digits with the value of Korobov~\cite{Korobov2006} reproduced in
Ref.~\cite{Tang2014}. These comparisons suggest an inconsistency between the tabulated energies
and the use of a single quoted central mass ratio. The exact numerical
mass inputs of Tang \textit{et al.} cannot be inferred uniquely from their
reported energies.

\section{Summary}

We have constructed an efficient angular representation of the nonrelativistic wave function of H$_2^+$ and HD$^+$ with
$\Sigma$, $\Pi$, $\Delta$, and $\Phi$ components. These include all angular components required for states of parity $(-1)^L$ with $L\leq3$. The scalar expansions in Eq.~\eqref{eq:42}
give accurate energies and electron--proton contact densities for
24 rovibrational states of H$_2^+$ with rather compact bases.
For the ground state, the observed basis convergence supports 38 significant digits.
At the CODATA 1986 and 2006 mass ratios, we obtain lower variational energies than those of the earlier calculations discussed in Sec.~\ref{sec:numerics}.
Our results at the CODATA 2002 and 2006 central mass ratios suggest an inconsistency between the tabulated energies and the mass ratio reported by Tang \textit{et al.}~\cite{Tang2014}.

The angular expansion in Eq.~\eqref{eq:14}
allows matrix elements to be generated automatically by symbolic algebra.
This construction can be applied to evaluate matrix elements of
relativistic and QED operators for the nonadiabatic hyperfine structure~\cite{KilichPachucki2026}.
In view of the remaining discrepancies between theory and experiment,
we plan to verify the hyperfine coupling coefficients in HD$^+$.

\begin{acknowledgments}
We thank Tymon Kilich for useful remarks regarding the parallelization of the numerical code.
\end{acknowledgments}

\end{document}